\documentclass[trackchanges]{aastex701}
\usepackage{amsmath}
\usepackage[normalem]{ulem}
\usepackage{hyperref}
\shortauthors{Hibbard \& Silk}
\newcommand{\vk}{\mathbf{k}}

\newcommand{\tPhi}{\tilde{\Phi}}

\newcommand{\DCMB}[1][]{\Delta_{\ell}^{\rm CMB}}

\newcommand{\Phik}{P_{\Phi}(k)}

\newcommand{\Wl}{\mathcal{W}_l}
\newcommand{\sigl}{\sigma_l^2}
\newcommand{\Mk}{\mathcal{M}(k)}

\newcommand{\wl}{w_l}
\def\simpropto{\lower.2ex\hbox{$\; \buildrel \propto \over \sim \;$}}
\def\ltsim{\lower.5ex\hbox{$\; \buildrel < \over \sim \;}$}
\def\gtsim{\lower.5ex\hbox{$\; \buildrel > \over \sim \;}$}
\begin{document}

\title{Unveiling the Dark Ages: A New Pathway Using Tomographical 21cm-CMB Cross-correlations }

\author[]{Joshua J. Hibbard}
\affiliation{Center for Astrophysics and Space Astronomy, Department of Astrophysical and Planetary Sciences, University of Colorado Boulder}
\affiliation{Space Sciences Laboratory, University of California, Berkeley, CA, USA}
\email[show]{hibbardjj@berkeley.edu}

\author[]{Joseph Silk}
\affiliation{Institut d'Astrophysique de Paris, Sorbonne University}
\affiliation{Department of Physics and Astronomy, Johns Hopkins University}
\affiliation{Beecroft Institute of Particle Astrophysics and Cosmology, Department of Physics, University of Oxford}

\email[show]{silk@iap.fr}
\begin{abstract}

%In the Dark Ages, some  tens of millions of  years after the last scattering surface of the cosmic microwave background, baryonic structures first developed to initiate the process of galaxy formation. 
The cosmic Dark Ages are comovingly adjacent to the last-scattering surface, and this proximity, in conjunction with the spectral redness of the primordial potential, makes the CMB and the Dark Ages measurably correlated on the largest scales.
We present simulated all-sky 21 cm maps of the associated density  fluctuations in the Dark Ages at $z < 200$ and provide tomographical deconstructions of (foreground-contaminated) 21cm fluctuation maps that we correlate with mock CMB maps of primordial temperature fluctuations. We find that utilizing all tomographic information of a Dark Ages survey allows us to improve the variance of the 21 cm--CMB cross-correlation by several orders of magnitude over the case of 21 cm auto-correlations with foregrounds. Inclusion of  cross-correlations suppresses the foreground mean and transforms the contaminating foreground into a variance term that averages down with mode count. Our results pioneer a pathway towards ultrahigh precision cosmology of the Dark Ages via low-frequency lunar far-side radio arrays.

\end{abstract}


\section{Introduction}
Data from the Cosmic Microwave Background (CMB) obtained by the Planck satellite~\citep{planck_collaboration_planck_2020} have revealed the power spectrum of the primordial density seeds which gave rise to  the observed large-scale structure in the Universe. After recombination, neutral hydrogen decoupled from the CMB and  baryonic structures began to develop  during the  period in the Universe that is known as the cosmic Dark Ages. 
%at $100\gtsim  z \gtsim  20$. 
%During this epoch, the initial density perturbations, imprinted in the (cold) dark matter and associated neutral hydrogen, grow linearly under gravitational contraction and eventual achieve nonlinearity and collapse. 0
%Imprinted at recombination, 
Maps of the CMB fluctuations have revolutionized cosmology by providing  precision measurements of the key cosmological parameters.
%at the percent level. 
The next step in early cosmology will be to map the hydrogen fluctuations in the Dark Ages that are inevitably associated with the growth of baryonic structures, from galaxies to clusters of galaxies, using the 21cm hyperfine line \citep{madau_21-cm_1997,shaver_can_1999}. 
%The predictions are in linear theory and straightforward, since the small amplitude fluctuations   have not yet formed stars whose emission of ionizing photons complicates the predicted 21 cm signal. 
The predictions are potentially far more powerful than the CMB signal, which involves  at most a million independent pixels (effective modes) due to the effects of radiation damping~\citep{silk_cosmic_1968,hu_physics_1996} and well beyond anything achievable with the new generations of galaxy surveys that involve billions of photometric redshifts. In contrast, Dark Ages 21 cm maps %potentially 
involve a trillion or more modes~\citep{cole_small-scale_2021}  
%due to the expected numbers of  galaxy building-block clouds and to 
that tap the power of redshift tomography~\citep{pritchard_21-cm_2012,liu_data_2020, Floss:2022grj}, 
%Unlike the CMB, which probes a single surface at $z\sim1100$, the 21cm line probes numerous two-dimensional surfaces each 
corresponding to different frequencies (or redshifts). 

Residual ionization  from the recombination of the early Universe constrains the coupling of CMB and baryonic temperature, and sets the redshift range $z\sim 40-200 $ and corresponding 21-cm 
frequency range  $\nu \sim 7-35$ MHz. The required sensitivity at low radio frequencies is only achievable outside the terrestrial ionosphere, and optimally from the lunar far side, the most radio-quiet environment in the inner solar system
~\citep{alexander_scientific_1975, bassett_characterizing_2020}.
Many experiments for low radio frequency Dark Ages detection and  mapping are underway or being planned, from single dipoles
~\citep{bale_lusee_2023}, to lunar orbital experiments \citep{chen_2021_dsl, rao_2023_pratush, acedo_2026_cosmocube}, and ultimately
to the deployment of large lunar interferometric arrays~\citep{burns_low_2021,polidan_farview_2024, chen_2024_laraf, brinkerink_2025_dex}.

A  major obstacle to be overcome will be the bright radio foreground from our galaxy and beyond~\citep{haslam_408-mhz_1982,rogers_spectral_2008}. In the Dark Ages band, the signal is overwhelmed by Galactic synchrotron emission with brightness temperatures of $10^4$--$10^6~\mathrm{K}$, exceeding the $\sim10~\mathrm{mK}$ signal by more than six orders of magnitude. 
%In the past, in order to detect the 21cm power spectrum of fluctuations,
Previous experiments have utilized foreground avoidance strategies which bin the interferometric auto-correlations in cylindrical Fourier space. In this flat-sky approximation at lower redshifts, the spectral smoothness of foregrounds is typically confined to low line-of-sight modes, leaving an end of reionization window or wedge to observe the 21cm fluctuations \citep[see e.g.][]{morales_2004_toward,vendantham_2012_imaging,parsons_2012_perbaseline}. However, in the Dark Ages, the foreground wedge contaminates nearly all modes \citep{pober_impact_2025}. 

%We argue here that 
Tomographic cross-correlations between foreground-contaminated, all-sky radio maps at Dark Ages frequencies and the CMB can help to improve constraints and decrease the foreground noise (i.e. variance). This approach exploits the fact that the low-frequency foregrounds (which are dominated by broadband synchrotron radiation produced by the galaxy) are statistically independent of the CMB, so that their contribution to the cross-power spectrum has zero expectation value at every multipole and wavenumber, while the CMB and 21\,cm fields remain correlated because they are linear functionals of a single realization of the primordial potential $\tPhi(\mathbf k)$ evaluated at comoving separations small enough that the shared large-scale modes have not yet decohered. Exploiting the latter correlation in particular, in conjunction with the 21 cm bi- and tri-spectrum, promises to be the ultimate probe of primordial non-Gaussianity for cosmic-variance limited surveys \citep{maldeacena_2003_nongaussian, cooray_2006_png, pillepich_2007_bispectrum, munoz_2015_primordial, 2025PhRvD.112d3523O}. 

What the Dark Ages shells share with the CMB are the long-wavelength components of the two-point correlation of the primordial potential. Our tomographic strategy exploits precisely this: for a maximum survey wavemode $k_{\max}$, correlating the CMB with many 21\,cm shells located at comoving distances $r$ simultaneously recovers information from the $N_{\rm eff}\simeq\Delta r\,k_{\max}/\pi$ independent radial modes the survey ($\Delta r)$ supports, rather than from a single shell.  The large foreground amplitude still enters the estimator variance, but it averages down with the available mode or multipole count, which for this observable is set by the coherent harmonic angular window and survey depth rather than by the angular resolution of the experiment.

While previous studies computing two-point correlation between the 21 cm line and the CMB have focused on lower redshifts and the reionization era correlations \citep{tashiro_detectability_2010,tanaka_cmbweak_2019}, reionization era polarization correlations \citep{ji_crosscorr_2023}, or cosmic birefringence induced by violations of Lorentz symmetry \citep{joshi_constraininglorentz_2026}, no other work to date has studied the correlations between the Dark Ages 21 cm line and the CMB primary temperature anisotropies.

\begin{figure}
    \centering
    \includegraphics[width=0.95\textwidth]{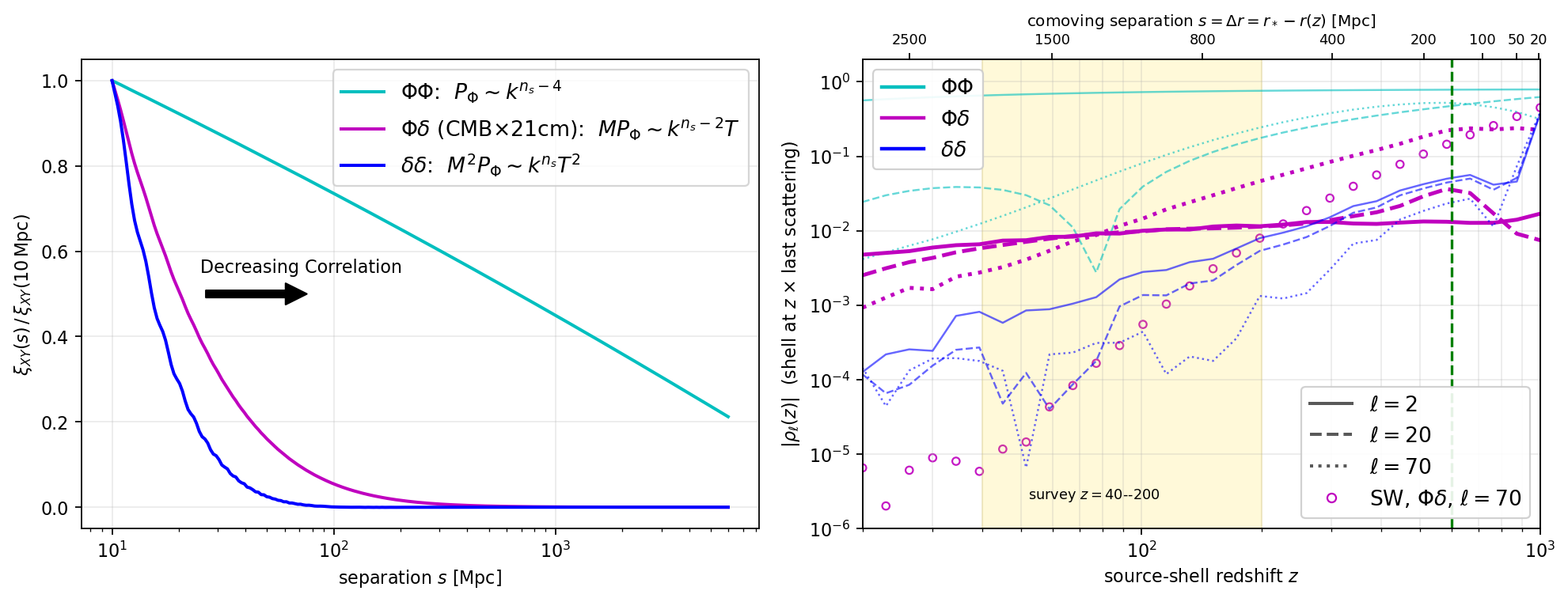}
    \caption{Left panel: real-space correlations (normalized to a comoving separation of 10 Mpc) for the $(\Phi,\Phi)$, $(\Phi,\delta)$, and $(\delta,\delta)$ field combinations as a function of separation from the CMB surface, with density-weighted correlations decorrelating exponentially. 
    Right panel: angular correlation coefficient $\rho_\ell$ as a function of redshift, field combination, and multipole for full \textsc{CAMB} CMB transfer functions in magenta, with $\phi,\delta $ at $\ell =2, 20, 70$ and  Sachs-Wolfe ($\ell= 70,$ circles).
    Extending the observable range to $z\sim600$ (dashed green line) reduces the radial separation from last scattering and increases the coherent multipole range above $\ell_c\approx71$. Shaded yellow region depicts typical observable range of an interferometric experiment.
    %observing the Dark Ages.
    }
    \label{fig:correlation}
\end{figure}

To investigate these tomographic cross-correlations, we have generated the first simulated high-resolution, all-sky radio maps of the Dark Ages fluctuations. First we outline the motivation behind the cross-correlations in Section \ref{sec:motivation}, with rigorous theoretical calculations of the 21 cm Dark Ages and CMB cross-correlations given in Section \ref{sec:full-cross-correlations}. We then develop the framework for calculating tomographic cross-correlations using all-sky 21 cm simulations along with mock CMB maps in Section \ref{sec:tomography}. We present our results in Section \ref{sec:results}, our estimates for the primordial power spectrum, including the case with contaminating foregrounds, and finally conclude in Section \ref{sec:conclusions}.
\section{Motivation: 21 cm and CMB Correlations from Geometric Proximity}
\label{sec:motivation}
The Dark Ages are geometrically unique among tracers of the primordial power spectrum: the 21\,cm shells at $z\sim40$--$200$ lie at comoving distances $r/r_*\simeq0.86$--$0.96$ of the CMB surface of last scattering at $r_*\simeq13.9$~Gpc, so the two fields sample nearly the same region of the primordial volume. As an example, for a galaxy survey at $z\sim0.7$ one has $r/r_*\simeq0.19$, and the correlation coefficient with the primary CMB falls correspondingly (see Figure \ref{fig:correlation}), which is why cross-correlations between low-redshift tracers and the CMB are pursued through secondary anisotropies rather than the primary field.  In this work we calculate the correlations between the 21 cm differential brightness temperature (equivalently, up to a
normalization in linear theory, the overdensity field) and the CMB anisotropy field.
The 21 cm differential brightness temperature can be written as~\citep{madau_21-cm_1997, shaver_can_1999, furlanetto_cosmology_2006,pritchard_21-cm_2012}
\begin{equation}
\begin{split}
    \delta T_{\rm 21}(\boldsymbol{x}) = 27 x_\mathrm{HI}(1+\delta_b)\left( \frac{\Omega_b h^2}{0.023} \right) \left( \frac{0.15}{\Omega_\mathrm{m}} \frac{1+z}{10} \right)^{1/2} \left( 1-\frac{T_\mathrm{CMB}}{T_\mathrm{S}} \right) \left[ \frac{H(z)}{H(z) + \partial_r v_r(\boldsymbol{x})} \right] ~~\text{mK} \\ 
    \approx \Bar{T}_{\rm 21} \left[ 1 + \delta_b(\boldsymbol{x}) - \frac{1}{H(z)} \partial_r v_r (\boldsymbol{x}) \right] ~~\text{mK} \label{eqn:diff-spin-temp}
\end{split}
\end{equation}
where we assume linear perturbation theory in the second line. Here $H(z)$ is the Hubble parameter (with reduced hubble parameter $h$), $\partial_r v_r$ is the comoving gradient of the comoving peculiar velocity along the line of sight (also proportional to the over-density to first order), and the global or sky-averaged brightness temperature is usually written as
\begin{equation}
    \Bar{T}_{\rm 21} \equiv 27 x_\mathrm{HI} \left( \frac{\Omega_b h^2}{0.023} \right) \left( \frac{0.15}{\Omega_\mathrm{m}} \frac{1+z}{10} \right)^{1/2} \left( 1- \frac{T_\mathrm{CMB}}{T_\mathrm{S}} \right) ~~\text{mK}.
\end{equation}
Here, $T_\mathrm{CMB}$ is  the CMB temperature, $T_\mathrm{S}$ is the neutral hydrogen spin temperature, $x_\mathrm{HI}$ is the fraction of neutral hydrogen, of order unity during the Dark Ages, and $\Omega_m, \Omega_b$ are the standard matter and baryon density parameters, respectively. During the Dark Ages, the spin temperature is coupled to the kinetic gas temperature via collisions until the Universe expands sufficiently that the collisional coupling becomes inefficient and the spin temperature relaxes back to the background CMB temperature, erasing the 21 cm signal until Cosmic Dawn begins and Lyman-$\alpha$ photons couple to the spin-temperature via the Wouthuysen-Field effect~\citep{wouthuysen_excitation_1952,field_spin_1959}.
%}

In linear theory, an accurate approximation for the Dark Ages, the differential brightness temperature is proportional to the overdensity of the baryon fields $\delta_b$, as seen in the second line of Equation \ref{eqn:diff-spin-temp}. Here we define $\tPhi(\vk)$ as the Newtonian primordial gravitational potential in Fourier space. It satisfies the two-point function: $$\bigl\langle\tPhi(\vk)\,\tPhi^*(\vk')\bigr\rangle
= (2\pi)^3\,\Phik\,\delta^{(3)}(\vk-\vk')$$ for the three-dimensional Dirac delta function $\delta^{(3)}$, and the dimensionful primordial power spectrum $\Phik \propto k^{n_s-4}$, where $n_s$ is the spectral index of primordial fluctuations \footnote{\texttt{21cmFAST} uses the convention $\Phik^{\rm 21cmFAST} = 2 \pi^2 \sigma_{\rm norm}^2 k^{n_s}$ for the primordial power spectrum. We relate them via a factor $k^4$ when comparing our simulations to the usual theoretical conventions.}. In the Dark Ages, we relate the overdensity and potential fields using the linearized Poisson equation: $$\delta_b \approx \delta(\vk) = \mathcal{M}(k)D(z) \tPhi(\vk) = k^2 T(k)D(z) \tPhi(\vk),$$ where $\mathcal{M}(k)$ is the usual Poisson kernel, $D(z)$ is the growth factor, and $T(k)$ is the matter transfer function. That baryons $\delta_b$ trace the total matter overdensity $\delta$ is an excellent approximation during the Dark Ages, although this assumption does introduce errors at the percent level \citep{flitter_2025_matter}.

We begin with the two-point correlation function $\xi(\boldsymbol{s}) = \langle f_1(\boldsymbol{x}) f_2(\boldsymbol{x} +\boldsymbol{s})\rangle$, where $f_i$ are the fields and
$\boldsymbol{s}$ is the comoving separation vector, and here the two points are positions on the CMB surface and on a 21 cm Dark Ages shell. We want to understand the behavior (or decoherence) of the fields $f_i = [\tPhi, \delta]$. Working in Fourier space, one can show that $\xi$ satisfies
\begin{equation}
    \xi_{p}(s) = \frac{1}{2 \pi^2} \int_0^{\infty} dk k^2 \mathcal{M}^p(k) \Phik j_0(ks) = \frac{1}{2 \pi^2} \int_0^{\infty} dk k^2 [k^2 T(k)]^p \Phik j_0(ks) 
\end{equation}
where $j_0$ is the $l=0$ spherical Bessel function. The power $p$ tells us which two fields are being correlated and therefore how many powers of $k$ and the matter transfer function are involved; for $p=[0,1,2]$ we have $(\Phi,\Phi)$, $(\Phi, \delta)$, and $(\delta, \delta)$, respectively, for shells separated by comoving distance $s$. The $p=1$ case represents cross-correlation between the 21 cm signal and the CMB, while the other two cases illustrate how the kernels in the integrand affect correlation as a function of comoving distance for either gravitational potentials ($p=0$) or overdensity fields ($p=2$). 

The left panel of Figure \ref{fig:correlation} shows the two-point correlation function as a function of separation $s$ from the CMB surface for three different field correlations, with $(\Phi, \Phi)$ in cyan, $(\Phi, \delta)$ in magenta, and $(\delta, \delta)$ in blue. The potential-potential correlation decorrelates logarithmically with separation, setting an upper bound on coherence, while the correlations involving powers of density fields decay exponentially, with the cross-correlation decaying more slowly than in the density-density case. This is because more of the weights in the former are red-weighted (concentrated at lower $k$), while the density-density weights tend to be blue-weighted and concentrated at the peak of the matter transfer function $T$ at $k_{\rm eq}$, where the latter is the comoving wavenumber at matter-radiation equality.

As a complementary exercise, we can furthermore calculate the angular cross-correlations between two shells at $r_1$ and $r_2$ for the different field combinations as:
\begin{equation}
    C_{\ell,p}(r_1,r_2) = \frac{2}{\pi} \int_0^{\infty} dk~k^2~\mathcal{M}^p(k) \Phik j_{\ell}(kr_1) j_{\ell}(kr_2), \hspace{1cm} \rho_{\ell}=\frac{C_{\ell,p}(r_1,r_2)}{\sqrt{C_{\ell,p}(r_1,r_1)C_{\ell,p}(r_2,r_2)}}
    \label{eqn:shell-shell-rho}
\end{equation}
where the second equation is the normalized correlation coefficient. These angular cross-correlations include the relative phase between the spherical Bessel functions, but still contain the same kernel $\mathcal{M}^p$ for the three field configurations indexed by the power $p$. In fact, for a Sachs-Wolfe (SW)-like CMB transfer function (which is just proportional to the primordial potential), the equation for the correlation coefficient is exact for all field configurations, including the cross-correlation between the CMB and the 21 cm line.

The right panel of Figure \ref{fig:correlation} show the correlation coefficient $\rho_\ell$ for all three field combinations as a function of redshift $z$, with the corresponding separation shown on the upper x-axis. The different linestyles (solid, dashed, and dotted) correspond to the correlation coefficients for the $\ell=2,20,70$ multipoles respectively using the full \texttt{CAMB} \citep{lewis_2011_CAMB} CMB transfer function. For comparison, we also plot (with magenta circles) one example of the cross-correlation using just the SW CMB transfer function at $\ell=70$. The field configurations are colored as in the left panel of the same figure. Finally, we note that the green dashed line marks the extreme edge of the Dark Ages at $z\sim600$ where the signal is predicted to be only about $\sim1~$mK in the global spectrum and thus extremely difficult to observe \citep{breysse_ultimate_2018}. Nonetheless, future experiments may have such precision.

These panels show that the correlation is controlled by the comoving lever arm $\Delta r = r_*-r(z_{\max})$. That is, a mode stays in phase between the two surfaces only while the phase difference $k\,\Delta r$ accumulated across that separation remains of order unity.  Since for spherical Bessel functions a multipole $\ell$ is sourced by $k\gtrsim\ell/\bar r$ with $\bar r=\tfrac12[r(z_{\max})+r_*]$, this confines the coherent range to $\ell\lesssim\ell_c\simeq\pi\bar r/\Delta r$, where the factor of $\pi$ is approximate and merely the multipole at which $\rho_\ell$ falls to $\simeq0.1$ (see Appendix~\ref{app:lc} for details). The density--density correlations, whose weight is concentrated near $k_{\rm eq}$, fall below $10^{-2}$ by the onset of the Dark Ages at $z\sim200$, whereas the redder CMB--21\,cm cross-correlations remain just below $10^{-1}$; at $z\sim200$ only multipoles $\ell\lesssim50$--$70$ survive. 

The choice of CMB transfer function matters here: the SW approximation decorrelates high multipoles considerably faster than the full \texttt{CAMB} calculation for higher multipoles (as seen in Figure \ref{fig:correlation}), whose Doppler and acoustic terms are out of phase with the SW piece, so that the $\ell=70$ cross-correlation (magenta) remains substantially stronger across redshift than its SW counterpart.  A survey reaching $z=600$ rather than $z=200$ lies four times closer to last scattering ($\Delta r=150$ vs $599$~Mpc) and quadruples the coherent angular range ($\ell_c\approx289$ vs $71$), while simultaneously gaining radial modes from the deeper lightcone (although the Dark Ages signal is correspondingly diminished, see \cite{breysse_ultimate_2018}).

\section{Full 21 cm Dark Ages and CMB Cross-Correlations}
\label{sec:full-cross-correlations}

\begin{figure}
    \centering
    \includegraphics[width=0.49\linewidth]{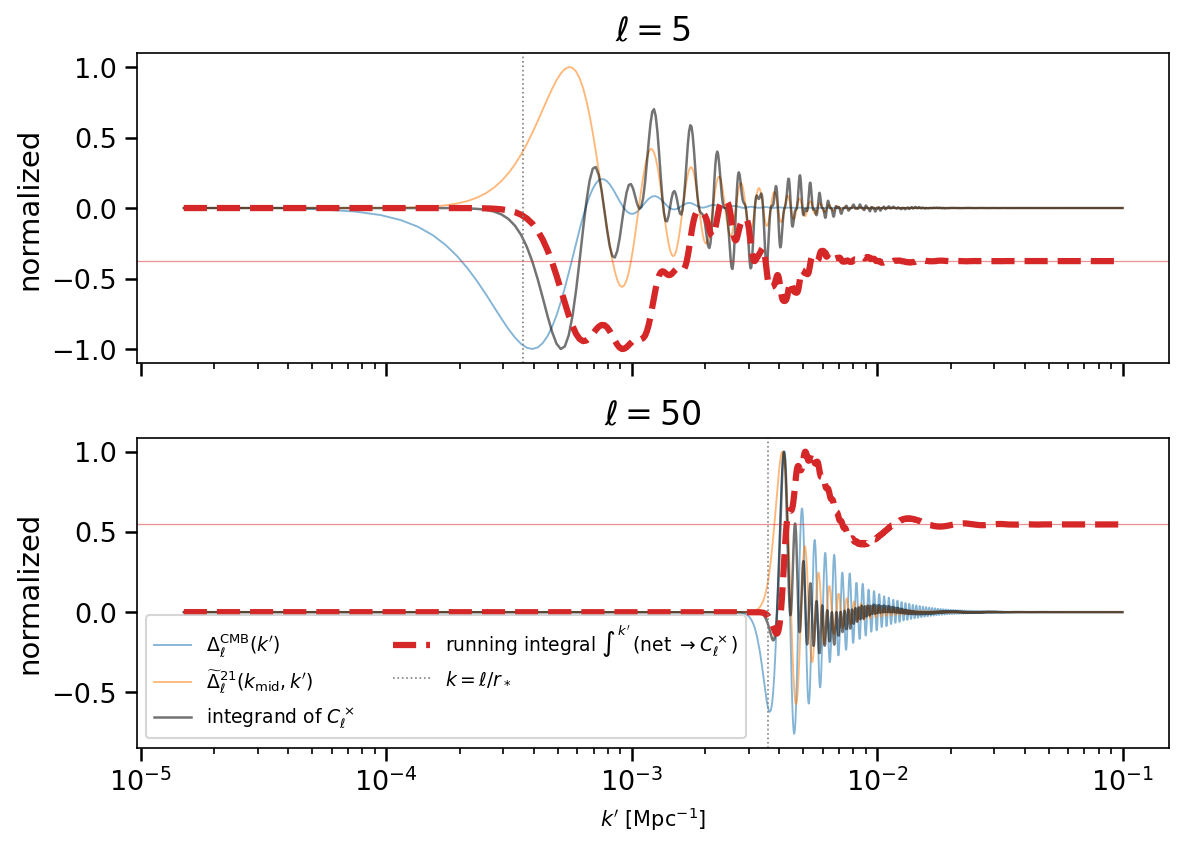}
    \includegraphics[width=0.49\linewidth]{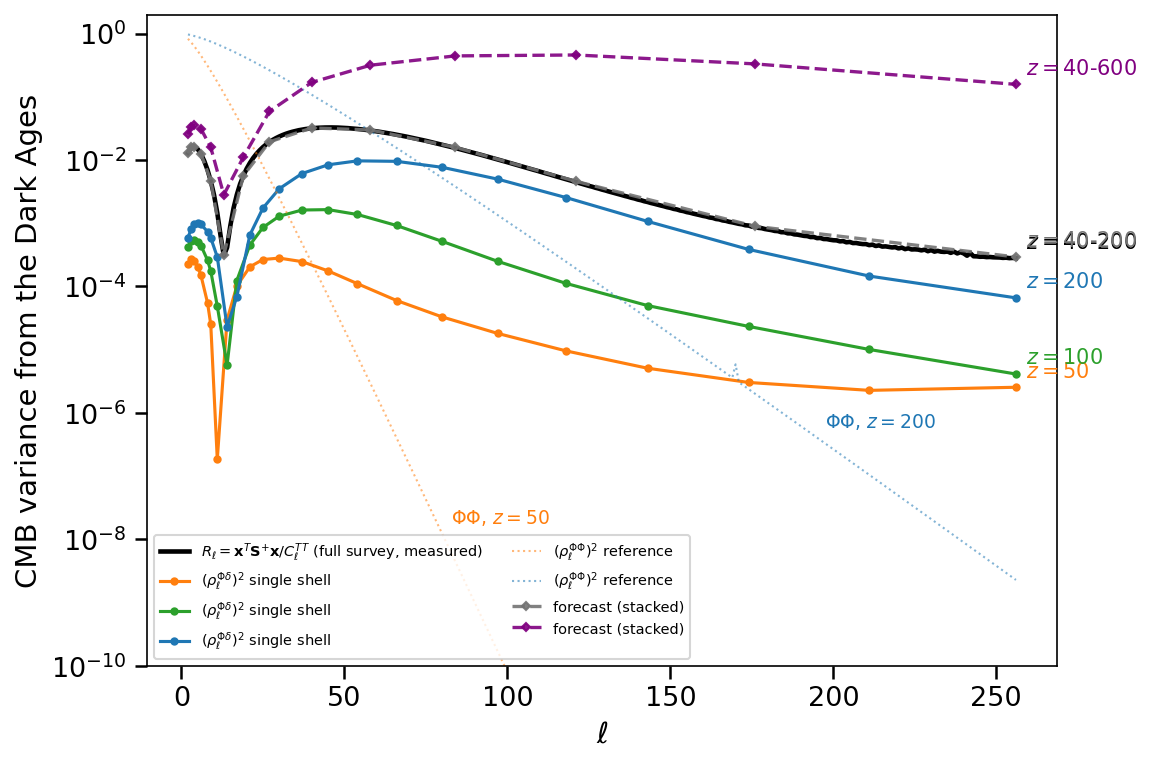}
    \caption{Left panel: overlap of the CMB and 21\,cm kernels that generate the cross-spectrum, shown for two multipoles as a function of the primordial wavenumber $k'$.  The blue and orange curves are the CMB transfer function and the 21\,cm transfer function.
    %, the latter evaluated at the fixed SFB wavenumber $k_{\rm mid}$ and already containing the radial projection $\int dr\,r^{2}\phi(r)\bar T_{21}(z)D(z)(1+f/3)\, j_\ell(k_{\rm mid}r)j_\ell(k'r)$.  
    Black curve is 
    %resulting 
    integrand of the cross-spectrum, and red dashed curve its running integral $\int^{k'}$, whose endpoint (thin horizontal line) is the full integral $C^{\times}_\ell(k_{\rm mid})$.  
   % Each curve is normalized to its own maximum absolute value, so only shapes, relative phases and the surviving fraction of the running integral are meaningful; individual signs are convention dependent and only the sign of the product is physical. 
    Dotted vertical line marks $k'=\ell/r_*$, the spherical Bessel function turn-on. Right panel: 
    %squared correlation coefficient for the 21 cm and CMB cross-correlations. 
    Colored curves show squared cross-correlations (21cm and CMB, for shells at redshift ($z=50,100,200$,  orange, green, and blue), while black curve shows the coefficient $R_\ell$ that conditions on the full stack of shells, using the simulated maps.  Purple-dashed and gray-dashed lines show the analytical coefficient $R_\ell$ when the survey range is extended to $z=600$ for  the Planck primordial power spectrum, and for our own survey using \texttt{21cmFAST}. Dotted orange and blue lines show reference potential-potential squared correlations at $z=50$ and $200$, respectively.}
    \label{fig:kernel-overlap-Rl}
\end{figure}

We now calculate the full cross-correlations between the 21 cm line and the CMB using the exact transfer functions. To avoid flat-sky approximations and for later sections, to capture all tomographic information accessible, we work in the spherical Fourier-Bessel (SFB) basis \citep{liu_2016_spherical}. 
The latter work decomposes fields into spherical harmonics for angular modes and spherical Bessel functions for radial modes, mapping $\vk \rightarrow (l,m,k)$. Any field can be decomposed in the SFB basis as
$$f_{\ell m}(k)=\sqrt{\tfrac{2}{\pi}}\!\int\! d^{3}r\,f(\mathbf r)\,j_\ell(kr)
Y^{*}_{\ell m}(\hat r).$$  The fields of interest here, the 21\,cm
differential brightness temperature and the CMB anisotropies, are linear in
the primordial potential $\tPhi(\mathbf k)$, and are therefore each specified
by a transfer function $f_A(k)$.  Inserting the Fourier representation of
$f(\mathbf r)$, expanding the plane wave in spherical harmonics, and carrying
out the angular integrals collapses the decomposition to a single radial
integral, $$
A_{\ell m}=\sqrt{\tfrac{2}{\pi}}\int dk\,k^{2}\,f_A(k)\,\Phi_{\ell m}(k),
$$
so that every field we consider differs only through its transfer function $f_A$. We can thus write the cross-covariance for any two-fields $A$ and $B$ that share a primordial potential $\Phik$ as
\begin{equation}
    \big\langle AB^{*}\big\rangle
=\frac{2}{\pi}\int dk\,k^{2}f_A(k)f_B(k)P_\Phi(k).
\label{eqn:general-cross-covariance}
\end{equation}
All that remains is to calculate the appropriate transfer functions.

To linear order $\delta T_{21}(\hat n,r)=\bar T_{21}(r)v(r)\delta(\mathbf r,z(r))$ from Equation \ref{eqn:diff-spin-temp}, where we have defined the linearized velocity term $v=1+f/3$, and $f$ is the linear growth rate (we assume that to linear order the velocity gradient is proportional to the over-density). A 21 cm Dark Ages shell at comoving radius $r$ in spherical harmonics (and using the linearized Poisson Equation again), is given by
\begin{equation}
a^{21}_{\ell m}(r)=\sqrt{\tfrac{2}{\pi}}\,\bar T_{21}(r)D(r)v(r)
\int dk\,k^{2}\Mk(k)j_\ell(kr)\Phi_{\ell m}(k).
\end{equation}
Projecting radially onto the SFB basis, we find
\begin{equation}
a^{21}_{\ell m}(k)=\sqrt{\tfrac{2}{\pi}}\int dp\,p^{2}
\underbrace{\sqrt{\tfrac{2}{\pi}}\mathcal{M}(p)K^{21}_\ell(k,p)}_{\Delta^{21}_{\ell}(k,p)}
\Phi_{\ell m}(p),
\quad
K^{21}_\ell(k,p)=\!\int\! dr\,r^{2}\phi(r)\bar T_{21}(r)D(r)v\,j_\ell(kr)j_\ell(pr),
\label{eq:a21}
\end{equation}
where we have defined the 21 cm transfer function as $$\Delta^{21}_{\ell}(k,p) = \sqrt{\tfrac{2}{\pi}}\mathcal{M}(p)K^{21}_\ell(k,p).$$ The kernel $K^{21}_{\ell}$ contains all radial information, projects into the 21 cm basis, and further couples the SFB mode $p$ to the potential mode $k$. Lastly, $\phi(r)$ defines the survey window for the Dark Ages, which we assume to be a function of radial distance only (i.e. our surveys are full-sky). 
 
Analogously, the CMB harmonic coefficients can be written as 
\begin{equation}
a^{\rm CMB}_{\ell m}=\sqrt{\tfrac{2}{\pi}}\int dk\,k^{2} \DCMB(k)
\Phi_{\ell m}(k),
\label{eq:aCMB}
\end{equation}
with $\DCMB$ the standard transfer function from \texttt{CAMB}. 

Combining Equations \ref{eqn:general-cross-covariance} with \ref{eq:aCMB} and \ref{eq:a21}, the 21 cm---CMB cross-correlation can be written as  
$$
%\begin{align}
C^{\times}_\ell(k)
\equiv
\left\langle
a^{\rm CMB}_{\ell m}
a^{21*}_{\ell m}(k)
\right\rangle
\\
=
\frac{2}{\pi}
\int dk'\,k'^2\,
\DCMB(k')
\int dp\,p^2\,
\Delta^{21,*}_{\ell}(p,k)
\left\langle
\Phi_{\ell m}(k')
\Phi_{\ell m}^{*}(p)
\right\rangle
%\nonumber 
$$
$$
=
\frac{2}{\pi}
\int dp\,p^2\,
\DCMB(p)\,
\Delta^{21,*}_{\ell}(p,k)\,
P_\Phi(p)
\\
= \sqrt{\frac{2}{\pi}}\,
\frac{2}{\pi}
\int dr\,r^2\,
\phi(r)\,
\bar{T}_{21}(r)\,
D(r)\,
v(r)\,
j_\ell(kr)\,
G_\ell(r)
\label{eq:cross}
%\end{align}
$$
where we have defined $G_\ell(r)$, and recognize it as the CMB--matter covariance at radius $r$:
\begin{equation}
G_\ell(r)
=
\int dp\,p^2\,
\DCMB(p)\,
\mathcal{M}(p)\,
P_\Phi(p)\,
j_\ell(pr).
\label{eq:Gl}
\end{equation}
In fact, this equation is exactly the full 21 cm, CMB transfer-function version of the shell-shell angular correlation given in Equation \ref{eqn:shell-shell-rho}. Therefore, all of the correlations that we calculated in the previous section and depicted in Figure \ref{fig:correlation} transfer exactly to this full 21 cm-CMB cross-covariance with the radial projection applied.

In the left panel of Figure \ref{fig:kernel-overlap-Rl} we show these correlations and plot explicitly the overlap of the CMB (blue) and 21 cm (orange) transfer functions versus $k$ for several example multipoles ($\ell=5,50$ for top and bottom subfigures, respectively). The black line shows the integrand of the cross-correlation $C^{\times}_\ell(k)$ as a function of $k$, while the red dashed line shows the actual running integral of the cross-correlation over wavenumber $k$. The cases involving the 21 cm kernel evaluate the SFB mode at the midpoint of the wavenumber grid. In each subfigure, the dotted vertical black line shows the turn-on point for the Bessel function at $k=\ell/r_*$, while the dotted red horizontal line shows where the integral converges, which for the low multipoles is nonzero.

Furthermore, we calculate the auto-correlations for the CMB and 21 cm angular coefficients as:
\begin{align}
C^{TT}_\ell
&=
\frac{2}{\pi}
\int dk\,k^2\,
\left|\DCMB(k)\right|^2
P_\Phi(k),
\qquad
C^{YY}_\ell(k)
=
\left(\frac{2}{\pi}\right)^2
\int dp\,p^2\,
\left|\mathcal{M}(p)\right|^2
P_\Phi(p)\,
\left|K^{21}_\ell(k,p)\right|^2,
\label{eq:autos}
\end{align}
where $T,Y$ label CMB and 21 cm, respectively. The auto-correlations will be necessary when calculating the variance of our cross-correlations and for tomography.

\begin{figure*}
    \centering
    \includegraphics[width=0.49\textwidth,height=0.38\linewidth]
    {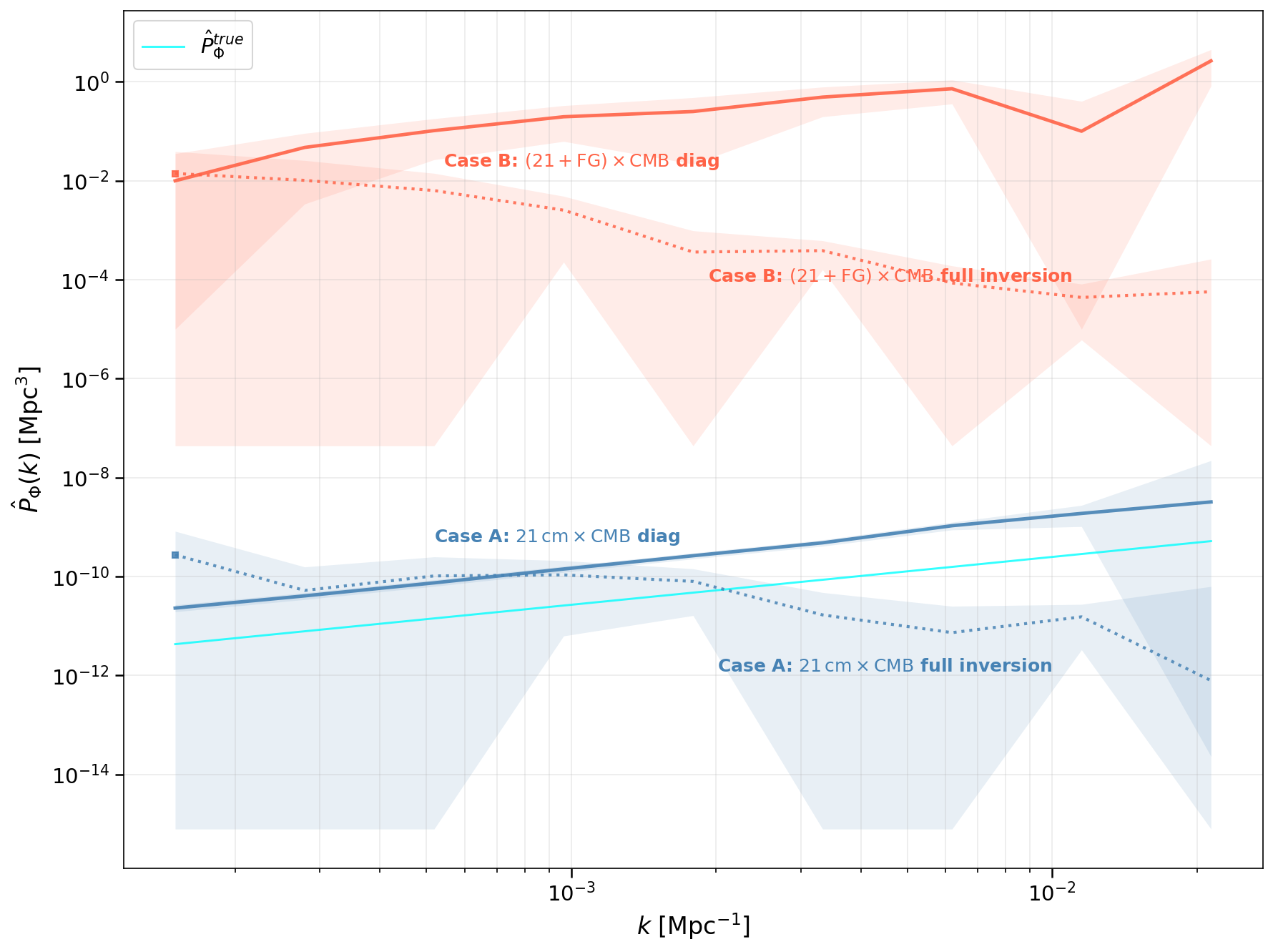}
    \includegraphics[width=0.49\textwidth,height=0.39\linewidth]{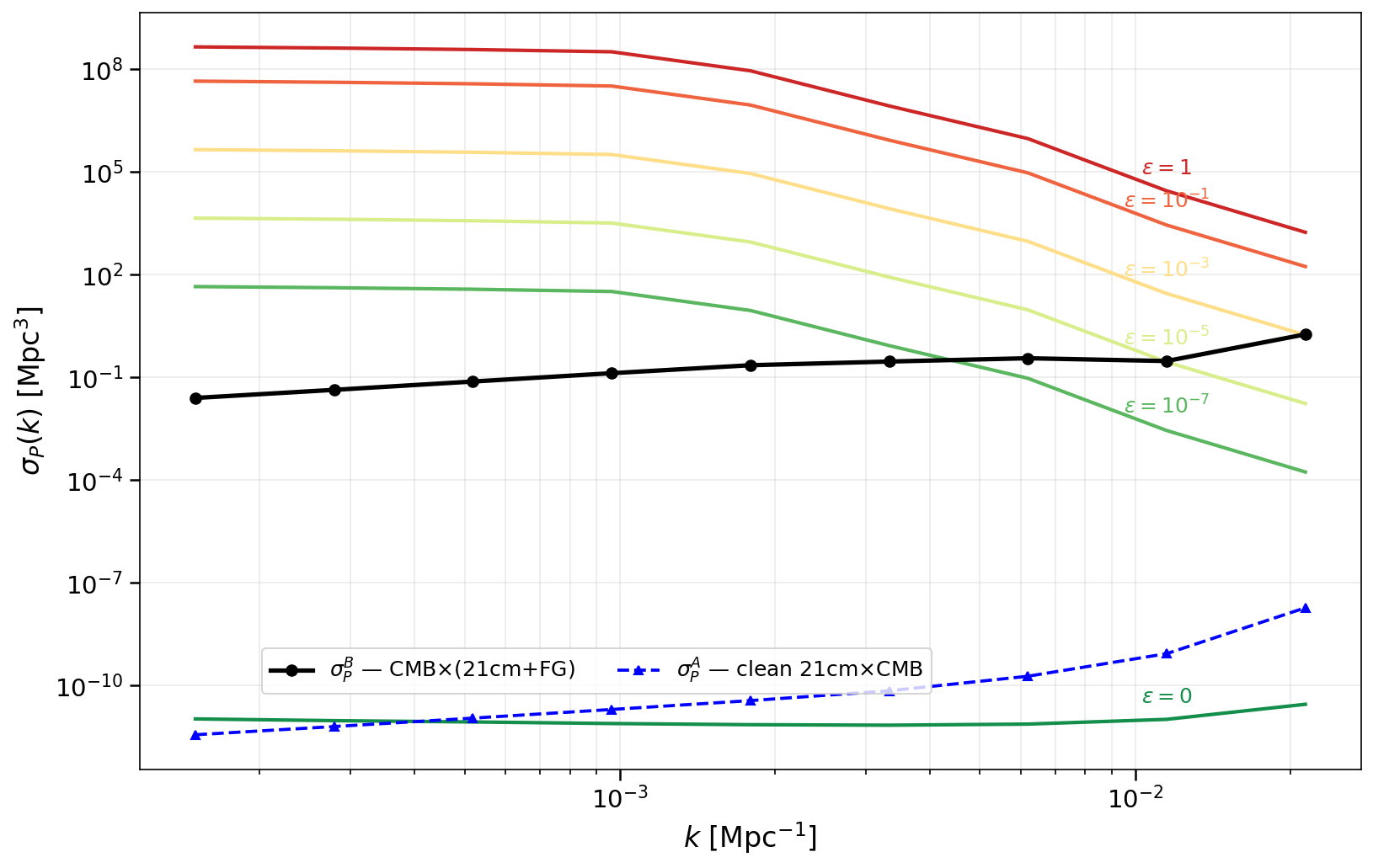}
    \caption{
    Left panel: Primordial power spectrum inferred for minimum-variance unbiased estimator formalism. Dark blue curves show estimate (our Case A) for the primordial power spectrum assuming we cross-correlate only the 21cm signal and the CMB:  solid blue line is for diagonal approximation, while dotted line uses full kernel inversion. Errors bands are for  $1-\sigma$ Fisher information estimate. Red curves show the primordial power spectrum inferred when including foreground contaminants (case B) for both  diagonal approximation (solid) and full inversion (dashed). Solid cyan line is input Planck primordial power spectrum (\texttt{21cmFAST} convention, proportional to $k^{n_s}$).  Right panel: Fisher estimate of the $1~\sigma$ noise of the primordial power spectrum. Case A is 
    blue dashed line, while case B is solid black line. Colored lines (red to green) show  cases when no CMB cross-correlations are used but foregrounds are included at varying levels of foreground residual $(\epsilon =1$ for full foreground auto-power to $0$ for full foreground removal).
    % JOSH: I DON"T SEE THIS IN LRIGHT PANEL!!!; color gradients refer to decreasing amounts of residual foreground. 
   % Including the cross-correlations with the CMB leaves a residual noise in the power spectrum estimate that is comparable to removing several orders of magnitude of foreground power.
    }
    \label{fig:powerspectrum_estimate}
\end{figure*}

\section{Tomographical Cross-Correlations} \label{sec:cross-correlations}
\label{sec:tomography}
\subsection{Theoretical Expectation and Mock Data}

Equation \ref{eq:cross} and the curves shown in Figure \ref{fig:correlation} give the correlations for single 21 cm Dark Ages shells with the CMB surface. However, as noted above, the Dark Ages give access to many shells at different redshifts (and thus comoving distances), offering many surfaces to cross-correlate with the CMB surface simultaneously---this is essentially tomography with the cross-correlations. Stacking many shells together ought to provide more information than just a single surface. The number of independent radial modes in the survey is given by $N_{\rm eff} \approx \Delta r k_{\rm max}/\pi $, which is roughly $\approx 47$ for the survey in this work. A deeper survey (i.e. higher redshift) gives access to more modes, as well as surfaces closer to the CMB surface.

In order to calculate tomographic cross-correlations with our all-sky Dark Ages simulations from \texttt{21cmFAST}, we need to correlate the images with a mock CMB map that carries the correct cross-covariance. Unfortunately, \texttt{21cmFAST} does not have the capability to produce CMB maps, but we can utilize the overdensity maps $\delta$ produced by \texttt{21cmFAST} instead to generate mock CMB coefficients with the correct statistical structure as follows: let $X=a^{\rm CMB,mock}_{\ell m}$ be the mock CMB coefficients and $\mathbf d=\{d_B\}$ be the observed overdensity shell multipoles from the simulation coadded into radial bins, $d_B=\sum_{i\in B}a^{\delta}_{\ell m}(r_i)$. Both are linear in
$\Phi_{\ell m}$ and Gaussian. Furthermore, define  $\Sigma_{XX}= \mathbb{E}[XX^*] =C^{TT}_\ell$ the CMB auto-correlations,
$x_B=\mathbb{E}[Xd^{*}_B]$ the CMB-overdensity cross-correlations (the same as the 21 cm-CMB cross-correlations up to a multiplicative factor), and $S_{BB'}=\mathbb{E}[d_Bd^{*}_{B'}]$ the overdensity auto-correlations. 

For the best linear predictor
$\hat X=\sum_B\mu_Bd_B$, demanding that the error in the predictor $\varepsilon=X-\hat X$ be
uncorrelated with every datum gives
$$
%\begin{equation}
0=\mathbb{E}[\varepsilon d^{*}_B]=x_B-\sum_{B'}\mu_{B'}S_{B'B}
\;\Longrightarrow\;
\boldsymbol\mu=\mathbf S^{-1}\mathbf x,
\qquad
\mathbb{E}[|\varepsilon|^2]=C^{TT}_\ell-\mathbf x^{\dagger}\mathbf S^{-1}\mathbf x .
\label{eq:wiener}
$$
%\end{equation}
Since $\varepsilon$ is Gaussian and uncorrelated with $\mathbf d$ it is
\emph{independent} of it, so Eq.~(\ref{eq:wiener}) is the exact conditional distribution
\begin{equation}
X\,|\,\mathbf d\sim\mathcal{CN}\Big(
\mathbf x^{\dagger}\mathbf S^{-1}\mathbf d,\;
C^{TT}_\ell-\mathbf x^{\dagger}\mathbf S^{-1}\mathbf x\Big).
\label{eq:cond}
\end{equation}
This is exactly the Wiener filter reconstruction of the mock CMB coefficients, given the overdensity maps.\footnote{We note that $\mathbf{S}^{-1}$ is extremely ill-conditioned, and therefore we form the pseudo-inverse by truncating to the most significant eigenmodes (given by the number of independent radial modes). }

%{\color{red}
\begin{figure}
    \centering
\includegraphics[width=0.6\linewidth,height=0.5\linewidth]{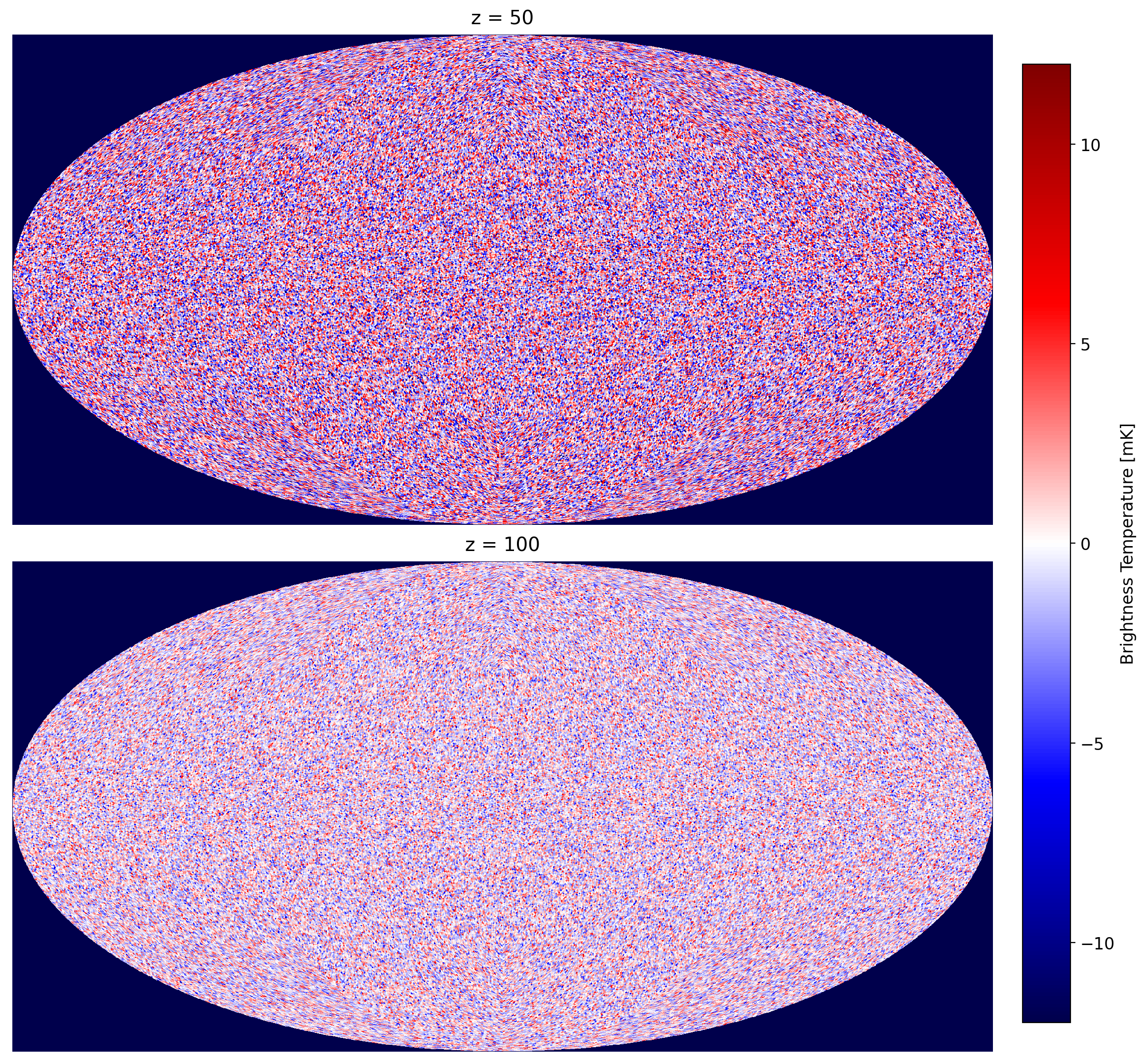}
    \caption{Healpix maps of the Dark Ages 21cm brightness temperature fluctuations in mK, with monopole removed. Each panel shows a mollweide projection of the entire sky, all pixels having equal area. The panels show maps of the Dark Ages at $z \sim 100$ to near its  global brightness temperature peak absorption at $z \sim 50.$ }
    \label{fig:healmap-and-ps}
\end{figure}

Our all-sky simulation (see Appendix \ref{app:all-sky-maps} for details) uses $250~\mathrm{Mpc}$ boxes projected onto \texttt{HEALPIX} maps~\citep{gorski_healpix_2005} with $N_{\mathrm{side}} = 128$, corresponding to $12{,}288$ pixels with a solid angle of $\sim 0.9~\mathrm{deg}^2$ per pixel
(Figure~\ref{fig:healmap-and-ps}).
A constrained realization draws from these maps,
$a^{\rm CMB, mock}_{\ell m}=\boldsymbol\mu^{\dagger}\mathbf d+n_{\ell m}$, where $n_{\ell m}$ is a random noise realization drawn from the conditional distribution. Because $a^{21}_{\ell m}(k)$ is a linear functional of $\mathbf d$ and $\mathbf S\boldsymbol\mu=\mathbf x$, one gets automatically
$$
\mathbb{E}[a^{\rm CMB, mock}a^{21*}(k)]=C^{\times}_\ell(k)$$ 
and
$$ \mathbb{E}\big[|a^{\rm CMB,mock}_{\ell m}|^{2}\big]=\boldsymbol\mu^{\dagger}\mathbf S\boldsymbol\mu+\mathbb{E}\big[|\varepsilon|^{2}\big]=\mathbf x^{\dagger}\mathbf S^{-1}\mathbf x+\Big(C^{TT}_\ell-\mathbf x^{\dagger}\mathbf S^{-1}\mathbf x\Big)=C^{TT}_\ell, 
$$
where we used the fact that the error is uncorrelated with the datum. The mock therefore carries the true cross-spectrum, and $n_{\ell m}$ restores the CMB cosmic variance that the conditional mean alone lacks. To calculate the mock CMB, we discretize on a wavenumber grid $\{k_a\}$ with quadrature
weights $w_a$, and define
$$
G_B(k)=\sum_{i\in B}D(z_i)j_\ell(kr_i),
\qquad
x_B=\frac{2}{\pi}\sum_a w_ak_a^{2}\Delta_\ell\Mk P_\Phi\,G_B,
\qquad
S_{BB'}=\frac{2}{\pi}\sum_a w_ak_a^{2}\Mk^{2}P_\Phi\,G_BG_{B'}.
\label{eq:disc}
$$
These equations are employed analytically to construct the CMB mock and do not depend upon the simulation input vector ${\bf d}$.

Given the mock CMB coefficients $a_{lm}^{\rm CMB, mock}$ and our \texttt{21cmFAST} Dark Ages simulation maps projected into the SFB basis $a_{lm}^{\rm T21}(k)$, following \citep{liu_2016_spherical} we write the cross-power spectrum statistic between the two map coefficients as
$$\hat C_l^{\times}(k)
  = \frac{1}{2l+1}\sum_m
  \rm Re[ a_{lm}^{\rm CMB,mock}\,(a_{lm}^{\rm T21}(k))^*]
  $$
  as an estimate of the true, theoretical ensemble average of the cross-correlations given in Equation \ref{eq:cross}.

Lastly, our conditional distribution calculation carries covariance $C^{TT}_\ell-\mathbf x^{\dagger}\mathbf S^{-1}\mathbf x$. In fact, this quantity is of considerable interest for assessing the information content available in tomographical Dark Ages and CMB cross-correlations. To see this, form the dimensionless ratio 
\begin{equation}
\;R_\ell=\frac{\mathbf x^{\dagger}\mathbf S^{-1}\mathbf x}{C^{TT}_\ell}
\in[0,1],\qquad
\mathrm{Var}(X|\mathbf d)=(1-R_\ell)C^{TT}_\ell.\;
\label{eq:Rell}
\end{equation}

We can see that $R_\ell$ is actually the multivariate generalization of our cross-correlation coefficient $\rho^{2}_\ell$ given in Equation \ref{eqn:shell-shell-rho}. It tells us, for a given mode, the fraction of the variance of the CMB that is explainable by 21 cm Dark Ages surveys. For a single datum, $R_\ell$ reduces to $x^{2}/S\,C^{TT}_\ell = (C^{\times}_\ell)^2 / C^{TT}_\ell C^{YY}_\ell$, exactly the square of the correlation coefficient. Because each multipole contributes $2\ell+1$ independent modes, $R_\ell$ is also the per-multipole Fisher weight for the cross-correlation, $(S/N)^2=\sum_\ell(2\ell+1)R_\ell/(1+R_\ell)$, so it sets the achievable significance directly.

\subsection{Estimating the Primordial Power Spectrum}

Ultimately we want to estimate the primordial power spectrum $\Phik$. If the latter is a smoothly and slowly varying function, then it can be factored out of the integral where it peaks, near $k\approx q$, giving 
$
%\begin{equation}
    C_l^{\times}(k)
  \approx \Phik \mathcal{W}_l(k)
%\end{equation}
$
for some kernel $\mathcal{W}_l(k)$, which can be read off from Equation \ref{eq:cross}. 
In the diagonal approximation, each $\hat C_l^{\times}(k)$ is an estimate of $\Wl(k)\,\Phik$.  We construct the linear estimator of $\Phik$ from the set of band-powers
$\{\hat C_l^{\times}(k)\}_{l=l_{\rm min}}^{l_{\rm max}}$:

\begin{equation}
  \hat P(k) = \sum_l \wl(k)\,\frac{\hat C_l^{\times}(k)}{\Wl(k)},
  \label{eq:Phat}
\end{equation}
subject to the \emph{unbiasedness constraint} $\sum_l \wl(k) = 1$. Using Lagrange multipliers, it can be shown that the minimum variance unbiased estimate of the power spectrum requires weights
\begin{equation}
    \wl(k) = \frac{\Wl^2(k)/\sigl(k)}{\displaystyle\sum_{l'}{\mathcal{W}}_{l'}^2(k)/\sigma_{l'}^2(k)} 
\end{equation}
where $\sigl(k)$ is the variance of the cross-power spectrum (see below),
%In general, 
%This variance 
and includes power from CMB auto-correlations, 21cm auto-correlations, and the cross-correlation power, as well as power from any contaminants, such as the galactic foregrounds and radiometer noise. Galactic foregrounds are anisotropic and strongly correlated across frequency, and  imprint a distinct, non-rotationally invariant signature in the cross-power spectrum \citep{liu_2016_spherical}. 

However, this approximation does not account for mixing between different modes, and therefore our estimator will tend to overestimate power. Instead, we reconstruct the primordial potential by discretizing the model as
\begin{equation}
C^\times_{a\ell}=\sum_b Q^\times_{a\ell,b}\,P_\Phi(p_b),
\qquad
Q^\times_{a\ell,b}=\sqrt{\tfrac{2}{\pi}}\;p_b^{2}\,\Delta p_b\,
\widetilde{\Delta}^{21,*}_\ell(k_a,p_b)\,\Delta_\ell^{\rm CMB}(p_b).
\end{equation}
All that remains is to invert
$\boldsymbol Q\equiv Q^\times_{a\ell,b}$. We regularize the solve via
%\begin{equation}
$$
%\boxed
{
\hat{\mathbf P}
=
(\mathbf F+\lambda \mathbf L^T \mathbf L)^{-1} \mathbf b,
} \ \ \ \
%\end{equation}
%$$
%\begin{equation}
\mathbf F = \mathbf Q^T \mathbf C^{-1} \mathbf Q,
\qquad
\mathbf b = \mathbf Q^T \mathbf C^{-1} \mathbf y,
%\end{equation}
$$
where $\mathbf L$ is the second-difference operator that regularizes the inversion with regularizer parameter $\lambda$, $\mathbf y$ is the vector of measured spectra $C^{\times}_{a\ell}$, $\boldsymbol{C}$ is their covariance matrix, and $\boldsymbol{F}$ is the Fisher estimate of the noise.

In the diagonal approximation, the noise reduces to the diagonal variance 
$$\sigl(k) \equiv \mathrm{Var}\!\left[\hat C_l^{\times}(k)\right]
  \propto C_l^{TT}\;C_l^{YY,\rm tot}(k)
          + |C_l^{\times}(k)|^2,$$
where 
$$
C_l^{TT,\rm tot} = C_l^{TT}+N_l^{\rm CMB}, 
\ \
C_l^{YY,\rm tot}(k)=C_l^{YY}(k)+N_l^{YY}(k)$$
are the total (signal
plus noise) auto-power spectra (taken from Equations \ref{eq:autos}). In all of our simulations, we assume a noiseless CMB and set $N_l^{\rm CMB} =0$.

For case A, we set $C_l^{YY}(k) = C_l^{\rm 21}(k)$ the 21 cm auto-correlations, and $N_l^{YY}(k)=0$. For case B, we calculate the auto-correlations from the combined 21 cm and foregrounds maps, so $C_l^{YY}(k) = C_l^{\rm 21}(k)+ C_l^{\rm FG}(k)$ and set the noise equal to the equivalent radiometer noise $N_l^{YY}(k) = C_l^{\rm FG}(k) / (\Delta \nu \Delta t)$, where the latter is the foreground contribution scaled by the dynamic range. For this work we use typical values for a large array such as integration time $\Delta t=10,000~$hrs and generate the channel width $\Delta \nu$ from our redshift spacing $\Delta z=0.1$.

We also generated all-sky foreground maps between $\nu=7-35~$MHz to add to our cross-correlation calculations using the Global-Sky Model \citep{oliveira-costa_2008_diffuse,price_2016_pygdsm,zheng_2017_improved}. The foregrounds at these low frequencies exhibit power of order $10^4 - 10^6~$K.

Foreground nulling itself does not depend on $R_\ell$: since the foregrounds are uncorrelated with the CMB, $\langle a^{\rm CMB}_{\ell m}a^{\rm FG*}_{\ell m}\rangle=0$
regardless. In fact, what $R_\ell$ controls is the residual \emph{variance}, since the dominant term in the ratio of the noise to cross-correlation signal is 
$$\sigma_\ell/C^\times_\ell\simeq(2\ell+1)^{-1/2}
\sqrt{C^{\rm FG}_\ell/C^{YY}_\ell}\,R_\ell^{-1/2}.$$ The shared-mode fraction or squared correlation coefficient $R_\ell$ thus sets what is available to overcome the foreground variance.

\section{Results} \label{sec:results}

The right panel of Figure \ref{fig:kernel-overlap-Rl} shows the tomographic estimate of the squared correlation $R_\ell$ as a function of multipole. The colored contours (orange, green, blue) represent the single-shell squared CMB, 21 cm cross-correlations for different redshifts (50,100,200, respectively), while the black contour shows the $R_\ell$ calculated from our tomographically stacked \texttt{21cmFAST} survey data correlated with mock CMB coefficients. One can see that the tomographic stacking provides a higher coherent CMB variance fraction than a single shell alone. We also generate an analytical forecast for a hypothetical survey covering $z=40-600$ (dashed purple line), showing that in principle, greater survey depth increases $R_\ell$ across all multipoles. Theoretically, a 21 cm global signal and power spectrum have been shown to exist at these extremely high redshifts \citep{breysse_ultimate_2018}, but they are at least an order of magnitude fainter than $z\leq200$ surveys, and are increasingly dominated by the effects of free-free processes.

The shape of $R_\ell$ is set by three competing effects that dominate in different multipole ranges.  At $\ell\lesssim10$, the CMB transfer function is dominated by the SW term, $\Delta_\ell^{\rm CMB}\propto
j_\ell(kr_*)$, and the geometric coherence between the two surfaces is near maximal ($\rho^{\Phi\Phi}_\ell\simeq0$); the modest value of $R_\ell$ here reflects not decoherence but the density weighting, since multipole $\ell$ is sourced by $k\gtrsim\ell/\bar r$ and at these very small wavenumbers the
matter power spectrum carries almost none of its variance.  In the range $\ell\sim10$--$30$, the Doppler and acoustic contributions to $\Delta_\ell^{\rm CMB}$ grow relative to the SW term and are out of phase,
so the overlap integral $\int dk\,k^2\Delta_\ell^{\rm CMB}\mathcal{M}P_\Phi j_\ell(kr)$ suffers a partial cancellation and passes through zero: this produces the dip, which is an interference feature of the transfer functions.  Beyond it, $R_\ell$ recovers and rises, because as $\ell$ increases the sampled wavenumber $k\simeq\ell/r_*$ moves toward the matter--radiation equality scale $k_{\rm eq}\simeq0.01\,\mathrm{Mpc^{-1}}$ (i.e.\ $\ell\simeq k_{\rm eq}r_*\simeq150$), where the matter power spectrum peaks; the survey is therefore increasingly well matched in $k$-space to the modes the CMB is sampling.  Finally, the geometric decoherence $\rho_\ell\sim(r/r_*)^{\ell}$ takes over: once $\ell\gtrsim\ell_c\simeq\pi\bar r/\Delta r$ the phase difference accumulated across the lever arm exceeds a half-cycle and the correlation is destroyed. The maximum of $R_\ell$ therefore occurs where the rising $k$-space matching is overtaken by the falling geometric coherence, near $\ell\simeq50$ for our $z=40$--$200$ survey ($\ell_c\simeq71$).  This also explains why a deeper survey gains most at high $\ell$: extending to $z=600$ raises $\ell_c$ to
$\simeq289$, moving the turnover well past the $k_{\rm eq}$ matching peak, so that $R_\ell$ rises to $\simeq0.25$ near $\ell\simeq80$ instead of $0.02$.

The left panel of Figure \ref{fig:powerspectrum_estimate} shows our calculation of the estimate of the primordial power spectrum for the different cases with the weights calculated appropriately. We show the primordial power spectrum estimate for case A in blue, case B in red. The cyan curve shows the true input dimensionless power spectrum used in \texttt{21cmFAST}. Error bars show the Fisher information generated from the full covariances and response kernels.

The right panel of Figure \ref{fig:powerspectrum_estimate} show the Fisher noise estimate (square root of model variance) for the various cases as a function of $k$. The blue dashed line shows Case A, while the black solid line shows Case B, both calculated with CMB cross-correlations. In contrast, the colored lines show the noise estimates for a power spectrum inferred from foreground-contaminated auto-correlations, with  full
foreground fraction in red, zero fraction in dark green, residual fractions at decreasing orders of magnitude (intermediate colors). The distinction is one of bias versus noise: foregrounds are uncorrelated with the CMB, contributing no mean,  and enter only through the estimator variance, whereas in the auto-correlation they enter at the level of the signal itself. Cross-correlation converts an additive contamination exceeding the signal by orders of magnitude into a noise term that averages down with the mode count, lowering the inferred noise level by \textit{three to five orders of magnitude} relative to the auto-correlation case.

\section{Conclusions} \label{sec:conclusions}

The cosmological Dark Ages offer a promising probe of fundamental cosmology and structure formation through measurement of the redshifted 21cm line of neutral hydrogen. In contrast with the two-dimensional CMB projection of 
angular modes, the 21 cm line of the Dark Ages allows for tomographic reconstructions of the early Universe by both measuring angular and radial (line of sight) modes that map to different redshifts between $200 \gtrsim z \gtrsim 40$. Contaminating foregrounds produced by galactic synchrotron emission, however, have so far made detection of the 21 cm line nearly impossible, as the elusive signal  is some six or more orders of magnitude fainter than the foregrounds. 

Here we propose a strategy for boosting the 21 cm signal and removing foreground contamination, namely tomographic cross-correlations between the CMB and foreground-contaminated 21 cm maps. First we calculate analytically the cross-correlation between the 21 cm emission and CMB anisotropies---we show that these correlations are nonzero for large-scale modes due to the geometric proximity of the Dark Ages to the CMB and the spectral redness of the shared primordial power spectrum.
We then utilized the code \texttt{21cmFAST} to generate all-sky simulations of the Dark Ages fluctuations. These are projected into the Spherical-Fourier Bessel basis  to make full use of their three-dimensional nature. We calculate
%outline the framework for calculating 
the tomographic cross-correlations of these simulated interferometer maps with a fiducial Planck primordial power spectrum CMB map. We then calculate the resultant estimate of the primordial power spectrum from the cross-power spectrum produced by the cross-correlations, as well as the suppression of the foreground noise. 

21-cm maps, such as those we have generated, potentially contain trillions of independent modes.
%—the darkest secrets of cosmology may finally be within reach. 
In particular, 21 cm observations offer a uniquely powerful probe of inflation through the detection of primordial non-Gaussianity at the anticipated level in multifield inflation of $\sigma(f_{NL}) \gtrsim 0.01$ \citep{maldeacena_2003_nongaussian, cabass_2017_howgaussian, celoria_2018_primordial}. 
In combination with our proposed tomographical cross-correlations of 21 cm and CMB maps  through their mutual dependence on the primordial power spectrum,   along with higher order correlation of  21 cm with CMB primordial nongaussianities at the bispectrum level   \citep{2025PhRvD.112d3523O}, allows a potential pathway towards exploitation of $f_{NL}$ that far exceeds the potential of any current \citep{2025A&A...702A.204J} or future   CMB experiment \citep{2025JCAP...08..034A}   $\sigma (f_{NL}^{CMB}) \gtrsim 10$,  or even next generation galaxy survey goals $\sigma(f_{NL}^{LSS}) \gtrsim 1$  \citep{2025arXiv250307923B}.

Realizing this goal will require 
%next-generation 
low-frequency lunar farside interferometric arrays, now being actively designed in the US, Europe, and China. The lunar farside provides a uniquely radio-quiet environment. All-sky 21cm maps of the Dark Ages are potentially one of the most powerful probes of fundamental ultra-precision cosmology.

\begin{acknowledgments}
JH would like to thank Steven G. Murray and Jordan Flitter for invaluable discussions and insights concerning the running of the simulations,
New College, Oxford for a Balzan grant, and IAP for hospitality. The authors would also like to thank the anonymous referee for invaluable feedback that dramatically improved this work. This work utilized the Blanca condo computing resource at the University of Colorado, Boulder. Blanca is jointly funded by computing users and the University of Colorado Boulder.
\end{acknowledgments}
\begin{contribution}
All authors contributed equally to this work.
\end{contribution}
\bibliography{references_DA}{}
\bibliographystyle{aasjournalv7}

\appendix
\section{All-sky maps}
\label{app:all-sky-maps}
We generate all simulations using a modified version of the publicly available code \textsc{21cmFAST} v4~\citep{mesinger_21cmfast_2011,murray_21cmfast_2020, munoz_impact_2022} that allows us to input arbitrary primordial power spectra, focusing on the evolution of matter density fluctuations $\delta_b$ and the corresponding 21\,cm differential brightness temperature $\delta T_{21}$. The code produces angular lightcones by tiling coeval simulation boxes along the line of sight, which in lightcone coordinates corresponds to redshift evolution. These are mapped to observer angular coordinates using comoving distances and angular interpolation, with random rotations and offsets applied to mitigate tiling artifacts.

All simulations adopt Planck 2018 cosmological parameters~\citep{planck_collaboration_planck_2020} and are generated using linear-theory matter perturbations with transfer functions computed via \textsc{CLASS}~\citep{lesgourgues_class_i_2011,blas_class_ii_2011}. Relative velocity effects between baryons and dark matter are included~\citep{munoz_impact_2022}, while discrete halo populations are excluded. Brightness-temperature fields are evolved self-consistently, and all simulations enforce \texttt{DIM} = \texttt{HII\_DIM} to ensure uniform resolution across all scales. The resulting fields probe spherical Fourier modes spanning $k_{\min} \simeq 0.02~\mathrm{Mpc}^{-1}$ to $k_{\max} \simeq 8.8~\mathrm{Mpc}^{-1}$.

Simulations employ logarithmic redshift sampling with $\Delta z = 0.1$, yielding $\mathcal{O}(10^3)$ slices per realization. Our all-sky simulation uses $250~\mathrm{Mpc}$ boxes projected onto \textsc{HEALPIX} maps~\citep{gorski_healpix_2005} with $N_{\mathrm{side}} = 32$, corresponding to $12{,}288$ pixels with a solid angle of $\sim 0.9~\mathrm{deg}^2$ per pixel.
Figure~\ref{fig:healmap-and-ps} shows the all-sky radio maps for two redshifts during the Dark Ages produced by our simulations and used in the tomographic cross-correlations. Each panel is cast into a HEALpix map containing $12,288$ pixels, with a corresponding pixel resolution of $\sim 0.9$~square degrees with the  monopole removed from the maps. 

\section{The coherent multipole window}
\label{app:lc}
For the SW limit ($\Delta T/T = \Phi(r_*\hat n)/3$) and Planck potential $P_\Phi \propto k^{-3}$, the angular cross-correlations between shells given by Equation ~(\ref{eqn:shell-shell-rho}) reduces to
$I_\ell = \int_0^\infty dk\,k^{-1} j_\ell(kr_1) j_\ell(kr_2)$.  Writing
$j_\ell(x) = \sqrt{\pi/2x}\,J_{\ell+1/2}(x)$ and applying the
Weber--Schafheitlin integral with $\mu=\nu=\ell+\tfrac12$, $\lambda=2$ yields,
for $x \equiv r_1/r_2 \le 1$,
\begin{equation}
I_\ell(r_1,r_2)=\frac{\pi\,\Gamma(\ell)}
{8\,\Gamma(3/2)\,\Gamma(\ell+3/2)}\;x^{\ell}\;
{}_2F_1\!\Big(\ell,-\tfrac12;\,\ell+\tfrac32;\,x^2\Big),\qquad
I_\ell(r,r)=\frac{1}{2\ell(\ell+1)} .
\label{eq:closedform}
\end{equation}
where the second equation is for equal radius shells, and formally sets the normalization of the correlation coefficient $\rho_\ell$, which is given by
\begin{equation}
\rho_\ell(r,r_*) = 2\ell(\ell+1)\,I_\ell(r,r_*)\;\sim\;
\Big(\frac{r}{r_*}\Big)^{\!\ell}.
\label{eq:rho_exact}
\end{equation}
The non SW transfer functions and 21 cm transfer functions alter this exact correlation, but this overall scaling still dominates the geometric correlation part and sets the decoherence scale as a function of multipole.

We can gain further insight by also examining some strict limits of the spherical Bessel functions in Equation \ref{eqn:shell-shell-rho}.  Using
$j_\ell(x)\approx 0$ for $x \lesssim \ell$ and
$j_\ell(x)\approx \sin(x-\ell\pi/2)/x$ for $x \gg \ell$, the two kernels become (after utilizing some trigonometric identities)
\begin{equation}
j_\ell(kr_1)\,j_\ell(kr_2)\;\approx\;
\frac{\cos(k\,\Delta r)-\cos(2k\bar r-\ell\pi)}{2k^2 r_1 r_2}.
\end{equation}
The second term oscillates quickly and integrates to zero for smooth $P(k)$. Keeping just the first term, the $k^2$ of the measure cancels the $k^{-2}$, the prefactors cancel in the normalized ratio, and we set the lower limit
$k_\ell = \ell/\bar r$ for the turn-on of the spherical Bessel function:
\begin{equation}
\rho_\ell \;\approx\;
\frac{\displaystyle\int_{k_\ell}^{\infty}\! dk\,P(k)\,\cos(k\,\Delta r)}
     {\displaystyle\int_{k_\ell}^{\infty}\! dk\,P(k)} .
\label{eq:rho_ratio}
\end{equation}
For a red primordial spectrum the spectral weight is concentrated at the lower limit. The argument of the cosine is the relative phase difference between the two shells, and so for $k \Delta r \ll 1$ the cosine is near unity and coherence is preserved. Therefore, the scaling for coherence between two red-weighted shells is roughly $k_\ell \Delta r \ll 1$ or when $\ell \Delta r / \bar r \ll 1$, giving critical multipole, up to a factor of order unity:
\begin{equation}
    \ell_c \sim \frac{\bar r}{\Delta r}.
\end{equation}
Solving the exact equation for $\rho_\ell=0.1$ (rather than the asymptotic form) gives $\ell \simeq 3.15 \bar r / \Delta r \simeq \pi \bar r / \Delta r$.

\end{document}